\documentclass[preprint, aps, amssymb]{revtex4-2}
\usepackage{amsmath}
\usepackage{graphicx}
\usepackage{tikz,xcolor,hyperref}
\usepackage[dvips]{epsfig}
\usepackage{array}
\usepackage{dcolumn}
\usepackage{romannum}
\usepackage{color}

\usepackage{amsthm}
\usepackage{tabularray}
\usepackage{kotex}
\usepackage[]{adjustbox}
\usepackage[normalem]{ulem}
\usepackage{placeins}
\usepackage{booktabs}

\AtBeginDocument{\pagenumbering{arabic}}

\allowdisplaybreaks

\usepackage{amsthm}
\newtheoremstyle{query}%
{}{}
{\color{red}}
{}
{\sffamily\bfseries}{:}{12pt}
{}
\theoremstyle{query}
\newtheorem{aq}{Author Query/Comment}

\newcommand{\baq}{\begin{aq}}
\newcommand{\eaq}{\end{aq}}

\begin{document}

\title{Mechanical and Structural Properties of Ultra-Low-Density Silica Aerogels Prepared by a Thermally Assisted One-Step TMOS Route}

\author{D. Park}
\author{K. Prakriya}
\author{J. W. Scott }
\author{X. Yuan}
\author{W. P. Halperin}
	\email{w-halperin@northwestern.edu}
	\affiliation{Department of Physics and Astronomy, Northwestern University, Evanston, IL, 60208, USA}

\date{\today}

\begin{abstract}
	Silica aerogels are relevant for diverse applications particularly studies of superfluid $^3$He imbibed within that require detailed control and characterization of the aerogel growth. This is the motivation for the present study. A thermally assisted one-step TMOS route was used to fabricate monolithic silica aerogels with porosities ranging from 99.05\% to 99.79\%. Separate small-volume vial tests showed that heating shortened gelation time from several days to several hours, providing a practical basis for the thermal processing of highly dilute wet gels. As the aerogel density decreased from 20.9 to 4.6 mg/cm$^3$, we find that the Young's modulus decreased from 3.51 to 0.16 kPa. At lower densities, scanning electron microscopy (SEM) revealed a more open and coarser morphology accompanied by a decrease in nitrogen-accessible surface area while small-angle X-ray scattering (SAXS) showed the mass-fractal character of the silica networks. At a nearly fixed porosity of approximately 99.07\%,  variations in processing temperature, base-catalyst loading, and processing period produced distinct changes in mechanical and structural properties, with moduli changing from 3.51 to 29.5 kPa. The lack of consistent correlations among modulus, BET surface area, and mass-fractal dimension indicates that  mechanical stiffness is sensitive to synthesis-dependent variations, not fully captured by these parameters. 
\end{abstract}


\maketitle


\section{INTRODUCTION}\label{sec:intro}

Silica aerogels are highly porous materials with an interconnected silica network and an open mesoporous structure. These aerogels can exhibit extremely high porosities of up to 99.9\% \cite{J.Non.Crys.Sold.145.44.Tillotson, Adv.Mat.24.776.Kucheyev}, large specific surface areas, often ranging from 500 to 1600 m$^2$/g, and low thermal conductivity close to 0.01 W K$^{-1}$m$^{-1}$ \cite{J.Non.Crys.Solids.145.207.Lu}. These properties have motivated applications in sensors, cryogenic thermal insulation\cite{J.Non.Crys.Solid.147.356.Fricke}, optical devices\cite{J.Non.Crys.Solid.225.335.Lawrence}, Knudsen pumps\cite{Appl.Mat.Int.7.18803.Zhao}, energy storage, and catalysis\cite{Appl.Cat.72.217.Pajonk}.

Beyond general applications, silica aerogels with particularly low densities can be attractive for specialized applications. For instance, their low and tunable refractive index makes them suitable for Cherenkov radiators\cite{RevSciInst.97.063301.Meaney} while their low density enables the capture of cosmic dust particles with reduced impact damage \mbox{\cite{Annu.Rev.EarthPlanet.Sci.34.385.Mark}} in low-Earth orbit\mbox{\cite{J.Non.Crys.Sold.186.415.Tsou}}. These applications motivate the development of reliable fabrication methods for uniform and mechanically stable aerogels in the ultra-low-density regime.

Moreover, silica aerogels provide a platform for studying quenched disorder in quantum fluids such as liquid $^3$He and $^4$He. Since the discovery of superfluid $^3$He embedded in aerogel in 1995\cite{PhysRevLett.75.661.spraque, PhysRevLett.74.4667.Porto}, quasiparticle scattering and the structural characteristics of aerogel have been shown to influence superfluid properties such as the suppression of the critical temperature $T_c$\cite{Phys.Today.71.30.Halperin}. In particular, previous high-frequency acoustic measurements in silica aerogel with 98\% porosity did not observe the characteristic attenuation peaks associated with order-parameter collective modes in the superfluid $B$ phase\cite{PhysRevLett.85.4325.Nomura, PhysRevLett.98.225301.Choi}. Decreasing aerogel density may weaken quasiparticle scattering by the silica network and facilitate the observation of these modes in the presence of disorder, motivating the development of ultra-low-density silica aerogels for our ongoing studies of collective excitations in weakly disordered superfluid $^3$He.

Silica aerogel fabrication generally involves wet-gel formation through hydrolysis and condensation of silica precursors, followed by solvent removal\cite{J.Mater.Process.Technol.199.10.Dorcheh, J.NanoMat.2010.409310.Gurav} typically through supercritical drying to minimize capillary-induced network collapse. In a conventional one-step process, the precursor, water, solvent, and catalyst are mixed in a single formulation. However, at the very low precursor concentrations required in the ultra-low-density regime, gelation can become prohibitively slow or fail to occur within practical timescales\cite{J.Non.Crys.Sold.145.44.Tillotson}.

To overcome this limitation, Tillotson et al.\cite{J.Non.Crys.Sold.145.44.Tillotson} developed a two-step sol-gel route for ultra-low-density silica aerogels. The silica precursor was first partially hydrolyzed and condensed under acidic conditions, and subsequent hydrolysis and condensation were accelerated under basic conditions to form a gel. Separating these stages allows better control of the relative rates of hydrolysis and condensation, facilitating gelation at very low precursor concentrations. Using this approach, they obtained aerogels with densities of 3--80 mg/cm$^3$ after supercritical drying.

Most studies of ultra-low-density silica aerogels have relied on two-step methods, with relatively few employing one-step methods, as summarized in Table \ref{tab:intro_comparison}. Kocon et al. \cite{J.Non.Crys.Solids.225.96.Kocon} studied the optimization of an acid-base two-step process for low-density silica aerogels. Hegde and Rao\cite{J.Sol-Gel.Sci.Technol.38.55.Hedge} reduced the gelation time from 3.5 days to approximately 18 h by increasing the temperature from ambient temperature to 70$^\circ$C and produced aerogels with densities as low as 18 mg/cm$^3$ using a two-step process. Using polyethoxydisiloxane (PEDS) instead of TMOS or TEOS, Chao et al. \cite{J.Non.Crys.Solids.355.492.Chao} obtained silica aerogels with densities as low as 5 mg/cm$^3$ through a two-step process, with gelation times of approximately 1 h. In addition, Kucheyev et al.\cite{Adv.Mat.24.776.Kucheyev} fabricated ultra-low-density silica aerogels with densities as low as 1 mg/cm$^3$ using a two-step method. These aerogels exhibited extreme compressibility with fracture strains exceeding 50\%. They also found that the modulus-density scaling $E\propto \rho^m$ in the ultra-low-density regime differed from the conventional behavior with $m\sim 3-4$ observed in higher-density aerogels.

Nevertheless, the one-step method remains attractive because of its simpler chemistry and fewer processing steps. Recently, Lazovski et al.\cite{J.Poros.Mat.28.1227.Lazovski} demonstrated base-catalyzed one-step routes for silica aerogels with densities of 25--150 mg/cm$^3$. Also, Savich et al.\cite{gels.12.796.Savich} showed that the gelation of highly dilute TMOS-based sols could be achieved at room temperature over 10--250 mg/cm$^3$ by progressively increasing the base-catalyst loading as the precursor concentration decreased. In contrast, thermal acceleration provides an alternative approach to gel formation at lower catalyst loadings. Although heating has been shown to shorten gelation times in two-step processes\cite{J.Non.Crys.Solids.355.492.Chao, J.Sol-Gel.Sci.Technol.38.55.Hedge}, the use of thermal treatment in one-step TMOS chemistry in the ultra-low-density regime remains largely unexplored.

Accordingly, this study investigates a thermally assisted one-step route for ultra-low-density silica aerogels. First, we demonstrate the fabrication of monolithic aerogels with porosities ranging from 99.05\% to 99.79\% by controlling the dilution of the silica precursor solution and heating the autoclave to approximately 90 $^{\circ}$C to promote gelation. Then, at a nearly fixed porosity of 99.07$\pm$ 0.02\%, we examine the effects of base-catalyst loading, processing duration and processing temperature on aerogel properties. These properties are characterized through nitrogen adsorption measurements for Brunauer–Emmett–Teller (BET) specific surface area, uniaxial compression tests for Young's modulus, scanning electron microscopy (SEM), and small-angle X-ray scattering (SAXS).

\begin{table*}[!t]
	\begin{ruledtabular}
		\begin{adjustbox}{max width=\textwidth}
		\begin{tblr}{|c|c|c|c|c|c|}
			\hline
			Ref.                                                                 & Method        & Precursor    & Catalyst                  & SCD medium              &  {Density range\\(mg/cm$^3$)}  \\ \hline
			Tillotson and Hrubesh (1992)\cite{J.Non.Crys.Sold.145.44.Tillotson}  & Two-Step      & TMOS         & Acid $\rightarrow$ base   & Non-alcohol solvent     &  3--80                         \\ \hline 
			Kocon et al. (1998)\cite{J.Non.Crys.Solids.225.96.Kocon}             & Two-Step      & TEOS         & Acid$\rightarrow$ base    & Alcohol                 &  2.7--80                       \\ \hline 
			Hegde and Rao (2006)\cite{J.Sol-Gel.Sci.Technol.38.55.Hedge}         & Two-step      & TEOS         & Acid $\rightarrow$ base   & Methanol                &  18                            \\ \hline       
			Chao et al. (2009)\cite{J.Non.Crys.Solids.355.492.Chao}              & Two-step      & PEDS         & Base                      & Ethanol                 &  5--50                         \\ \hline   
			Kucheyev et al. (2012)\cite{Adv.Mat.24.776.Kucheyev}                 & Two-step      & TMOS         & Acid $\rightarrow$ base   & Methanol                &  1--50                         \\ \hline 
			Lazovski et al. (2021)\cite{J.Poros.Mat.28.1227.Lazovski}            & One-step      & TEOS         & Base                      & Ethanol                 &  25--150                       \\ \hline 
			Savich et al. (2026) \cite{gels.12.796.Savich}                       & One-step      & TMOS         & Base                      & Acetonitrile                 &  10--250                       \\ \hline 
			This work                                                            & One-step      & TMOS         & Base                      & Methanol                &  4.6--20.9	             	   \\
			\hline
		\end{tblr}
		\end{adjustbox}
	\end{ruledtabular}
	\begin{flushleft}
		\footnotesize
		$\cdot$ TMOS = Tetramethoxysilane\\[-10pt]
		$\cdot$ TEOS = Tetraethoxysilane\\[-10pt]
		$\cdot$ PEDS = Polyethoxydisiloxanes\\[-10pt]
		$\cdot$ SCD = Supercritical drying \\[-10pt]
	\end{flushleft}
	\caption{Comparison of representative fabrication methods for ultra-low-density silica aerogels, including the one-step method used in this work. All aerogels listed here were prepared using supercritical drying.}
	\label{tab:intro_comparison}
\end{table*}


\section{Fabrication method}\label{sec:fabrication}

\begin{table}[!t]
	\centering
	\begin{tabular}{c c c c c}
		\hline
		Sample name           & TMOS & H$_2$O  & MeOH     &  B                  \\ \hline
		P99.0-Bxx-Dx-Txx 	  &	1    &   0.25  &  17.2    &  3, 10, 15, 30      \\ 
		P99.3-B30-D3-T90      & 1    &   0.25  &  25      &  30                 \\ 
		P99.6-B30-D3-T90      & 1    &   0.5   &  40      &  30                 \\ 
		P99.8-B30-D3-T90      & 1    &   0.5   &  100     &  30                 \\
		\hline
	\end{tabular}
	\caption{Nomenclature and composition of the prepared silica aerogels. The values of TMOS, H$_2$O, and MeOH are relative volume ratios normalized to $V_{TMOS}=1$. The sample nomenclature is described in the text. In the designation P99.0-Bxx-Dx-Txx, x denotes the numerical value of the corresponding processing parameter.}
	\label{tab:fab_composition table}
\end{table}

In this study, silica aerogels were synthesized using a base-catalyzed one-step sol--gel process, with TMOS (tetramethyl orthosilicate, 99\%, Thermo Fisher Scientific), methanol (HPLC grade, Fisher Chemical), ammonium hydroxide solution (ACS reagent, 28.0--30.0\% NH$_3$ basis), and deionized water.

Nominal 100 mL batches of silica sol were prepared according to Table \ref{tab:fab_composition table}. TMOS and methanol were first combined.  Separately, 10 mL of deionized water was mixed with ammonium hydroxide solution according to the catalyst loading $B$. The catalyst loading was defined as $B=V_{NH_4OH(aq)}/V_{H_2O}$ in units of $\mu$L/ mL (omitted hereafter). Values of $B=$\,3, 10, 15, and 30 were examined. The required aliquot of the aqueous catalyst solution was added to the TMOS--methanol mixture, and the resulting sol was stirred for approximately 10 min at room temperature. For formulations targeting porosities of 99.6\% and above, the water-to-TMOS volume ratio was doubled to promote gel formation in the highly dilute sols.

A portion of the prepared sol was poured into a 100 cm$^3$ stainless-steel chamber containing vertically aligned, open-ended borosilicate glass tubes  as molds for the aerogel monoliths. The chamber was then closed with a stainless-steel lid and placed inside a stainless-steel autoclave, which was then sealed to minimize solvent evaporation during thermal processing. 50 mL of methanol was added to the autoclave as a pressure buffer during supercritical extraction, similar to the procedure of Poco et al.\cite{MRS.Proc.431.297}.

The target processing temperature $T$ was set to 22, 65, or 90 $^\circ$C, and the total processing period $D$ was set to 3, 5, or 8 days. For the 65 and 90 $^\circ$C treatments, the autoclave was gradually heated to the target temperature over approximately 10 hours and then maintained at that temperature for the remainder of $D$, whereas the samples at $T=22 ^\circ$C were maintained at room temperature. Because the gel point could not be observed directly, $D$ included both gelation and subsequent aging.

Following gelation and aging, the autoclave was heated above 240 $^\circ$C, exceeding the critical temperature of methanol, over approximately 18 h. Once supercritical conditions were reached, methanol was gradually vented over approximately 15 h while maintaining the temperature above 240 $^\circ$C, followed by cooling to room temperature over approximately 15 h.

The aerogel batches were designated as Pxx-Bxx-Dxx-Txx, where Pxx represents the nominal target porosity in percent, Bxx the catalyst loading, Txx the target processing temperature in $^\circ$C, and Dxx the total processing period in days. Each processing condition was represented by one independently prepared aerogel batch.


\section{Measurements}

\subsection{Sample Preparation and Porosity Measurements}
After drying, the silica aerogels were carefully removed from the borosilicate glass tubes and sectioned into cylindrical specimens approximately 4.8 -- 8 mm in height using a diamond saw mounted on a lathe. The bulk density $\rho_{\mathrm{a}}$ was calculated from the geometric volume and the mass measured using a Mettler AE163 microbalance. The porosity was calculated as a percentage
\begin{align*}
	P = \left(1 - \frac{\rho_{\mathrm{a}}}{\rho_{\mathrm{skel}}}\right) \times 100,
\end{align*}
where $\rho_{\mathrm{skel}}=$2.196~$\mathrm{g/cm^3}$ is the skeletal density of silica. The density and porosity are reported as the mean $\pm$ standard deviation of specimens from each batch, typically three or more. Specimen counts, densities, and porosities for each batch are listed in Table \ref{tab:SM1}. Unless otherwise stated, the reported uncertainties in this work represent within-batch variations rather than batch-to-batch reproducibility.


\subsection{BET analysis}

The specific surface area, $S_{\mathrm{BET}}$, was determined by the Brunauer--Emmett--Teller (BET) method, using nitrogen adsorption at 77 K with Micromeritics 3Flex analyzer over a relative pressure range of $p/p_0 = 0.05$--$0.30$. Prior to adsorption measurements, the fragments from a representative specimen of each batch were degassed under vacuum at $100^{\circ}\mathrm{C}$ for 24 h using Micromeritics Smart VacPrep with a final outgassing rate below $0.0025\,\mathrm{mmHg/min}$. The uncertainty in the BET specific surface area was estimated by propagating the uncertainties associated with the sample mass measurement and the BET fitting procedure.

The total specific pore volume, $V_{\mathrm{pore}}$, was estimated from the measured silica aerogel density:
\begin{align}
	V_{\mathrm{pore}}
	=
	\frac{1}{\rho_{\mathrm{a}}}
	-
	\frac{1}{\rho_{\mathrm{skel}}},
\end{align}
where $\rho_{\mathrm{a}}$ and $\rho_{\mathrm{skel}}$ are the bulk and skeletal densities, respectively.

Assuming cylindrical pore geometry, the effective average pore diameter was calculated;
\begin{align}
	D_{\mathrm{pore}}
	=
	\frac{4V_{\mathrm{pore}}}{S_{\mathrm{BET}}}.
\end{align}
$D_{\mathrm{pore}}$ is a derived geometrical descriptor rather than a direct measurement of the pore-size distribution. 


\subsection{Small-Angle X-ray Scattering (SAXS) Measurements}

Silica aerogels commonly show mass-fractal scattering over an intermediate $q$-range ($a\ll q^{-1}\ll \xi$), where $a$ is primary silica building unit size and $\xi$ is the upper cutoff length of the fractal structure. In this regime, the Teixeira mass-fractal model\cite{J.Appl.Crystallogr.21.781.Teixeira} reduces to 
\begin{eqnarray}\label{eq:mass_fractal}
	I(q) \propto q^{-D_m}
\end{eqnarray}
where $D_m$ is the mass-fractal dimension ($1<D_m < 3$). At higher $q$, the scattering intensity was fitted to
\begin{eqnarray}
	I(q) \propto q^{-\alpha}.
\end{eqnarray}
The exponent $\alpha$ characterizes the high-$q$ scattering behavior with $\alpha=4$ corresponding to Porod scattering from a smooth surface. The fitted values of $\alpha$ are provided in Table \ref{tab:SM1}.

SAXS measurements were performed using a Rigaku SMAX3000 under vacuum at room temperature with specimens approximately 5 --8 mm in thickness. Power-law fits were performed over $0.1 \lesssim q \lesssim 0.5 $nm$^{-1}$ for $D_m$ and over $0.9 \lesssim q \lesssim 2 $nm$^{-1}$ for $\alpha$, independent of a normalized intensity.


\subsection{Scanning Electron Microscopy (SEM)}

After density measurement, small fragments from the interior of the silica aerogel samples were mounted on SEM stubs using a thin layer of silver paste and coated with an 8 nm osmium layer using a Filgen OPC60A osmium coater to reduce charging. SEM images were acquired using a Hitachi SU8030 at accelerating voltages of 1--2 kV. Because conductive coatings can introduce imaging artifacts in silica aerogels\cite{poly.13.588.Juhasz}, the SEM images were used only for qualitative morphological comparisons.

\subsection{Mechanical Characterization of Low-Density Aerogel}

Uniaxial compression measurements were performed using an Intell-Lab PM-300N precision balance and a micrometer head, following the approach of Zimmerman et al. \cite{JLTP.171.745.Zimmerman}. A cylindrical aerogel specimen sectioned from a monolithic aerogel was placed inside a glass tube for alignment during compression and the assembly was positioned on the balance pan. A thin circular glass coverslip was placed on top of the aerogel to distribute the applied load uniformly over the sample surface. The micrometer head was lowered in displacement increments of 5.12 $\mu$m up to a nominal strain of approximately 7--10\%. 

The nominal compressive stress $\sigma$ and strain $\epsilon$ were calculated as $\sigma = \Delta mg/A$ and $\epsilon = \Delta h/h_0$, respectively, where $\Delta m$ is the change in the balance reading, $g$ is the gravitational acceleration, $A$ is the specimen cross-sectional area, $h_0$ is the initial specimen height, and $\Delta h$ is the imposed micrometer displacement. Because sectioned surfaces of the specimens were not perfectly parallel, the very low strain region was excluded from the fitting. The modulus $E$ was determined from the slope of the linear region of the stress-strain curve over 1--4\% nominal strain. 

The effective stiffness of the apparatus, determined by compressing a copper rod, was approximately 10 kN/m, compared with the maximum measured stiffness of the aerogel specimens ($\sim$ 0.2 kN/m), suggesting an apparatus compliance contribution of at most approximately 2\% to the imposed displacement. The modulus is therefore reported as an apparent compressive modulus $E$ as mean $\pm$ standard deviation. The number of mechanically tested specimens for each batch is listed in Table \ref{tab:SM1}.


\section{Results and Discussion}


\subsection{Wet-gel formation time}\label{sub:welgel}

\begin{table}[!t]
	\begin{ruledtabular}
		\begin{adjustbox}{max width=\textwidth}
		\begin{tabular}{cccccc}
			Target porosity (\%) & $B$     & 22$^\circ$C & 50$^\circ$C  & 70$^\circ$C & 90$^\circ$C \\ \hline
			99.0				 &  3      & 3 d         & 15 h      &   10 h      & 3 h    \\ 
			99.0				 &  7      & 3 d         & 10 h      &   7 h       & 2 h    \\ 
			99.0				 &  30     & 2 d         & 4 h       &   2 h       & 1 h    \\ 
			99.0				 &  100    & 1 d         & 2 h       &  $<$1 h     & $<$ 1 h    \\ 
			99.3				 &  30     & 6 d         & 15 h      &   12 h      & 9 h   \\ 
			99.6				 &  30     & 8 d         & 36 h      &   24 h      & 13 h   
		\end{tabular}
		\end{adjustbox}
	\end{ruledtabular}
	\caption{Approximate wet-gel formation times of high-porosity silica gels prepared under different target porosities, temperatures, and base-catalyst loadings $B$. Gelation time was determined by periodically tilting vials and corresponds to the time at which the sol no longer flowed upon gentle tilting. Because the samples were inspected at discrete time intervals, the reported values should be regarded as approximate wet-gel formation times. 
	}
	\label{tab:gelation_time}
\end{table}

To identify practical processing conditions for the one-step route, wet-gel formation times were measured under the conditions listed in Table~\ref{tab:gelation_time}, without subsequent supercritical drying. For each condition, approximately 2--3 mL of the sol was transferred into a glass vial and held at the selected temperature. Unlike the vial samples, the autoclave batches underwent an approximately 10 h heating ramp for the 65 and 90$^\circ$C treatments. Therefore, the vial measurements were used to compare relative gelation kinetics, rather than to determine the exact gel points or post-gel aging durations of the autoclave batches.

As summarized in Table~\ref{tab:gelation_time}, heating shortened the approximate gelation time from days to hours, depending on the temperature and base-catalyst loading. This trend was evident in the 99.0\% target-porosity samples, for which increasing the temperature from 22 to 90$^{\circ}$C reduced the gelation time to a few hours or less for all base-catalyst loadings. The reduction was further enhanced by increasing the amount of NH$_4$OH(aq) added to the water phase, as expected from prior studies\cite{Sol.State.Sci.6.945.Rao}. Increasing $B$ from 3 to 100 reduced the gelation time from 15 to 2 h at 50$^{\circ}$C and from 3 h to less than 1 h at 90$^{\circ}$C.

At a fixed base-catalyst loading of $B=30$, gelation times increased with target porosity, consistent with the lower silica content of the starting sol. Nevertheless, the 99.3\% and 99.6\% target-porosity samples formed wet gels within 9--13 h at 90$^{\circ}$C, compared with about a week at 22$^{\circ}$C. These results indicate the practical benefit of thermal treatment for highly dilute one-step compositions.


\subsection{Description of Low-Density Aerogels with Porosities from 99.05\% to 99.79\%}

\begin{figure}[!htbp]
	\includegraphics[width =\columnwidth]{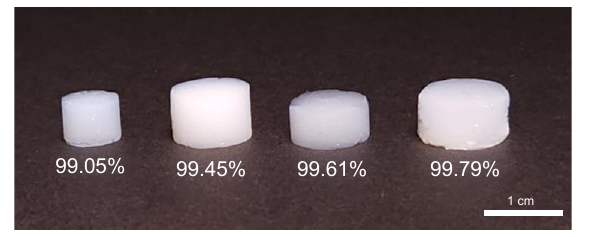}
	\caption{Representative cylindrical aerogel specimens sectioned from low-density monolithic silica aerogels used for uniaxial compression measurement, with measured porosities of 99.05\%, 99.45\%, 99.61\% and 99.79\% from left to right. The aerogels were formed in cylindrical glass tubes and cut to a height of approximately 5--6 mm after supercritical drying. Physical quantities of these aerogels are summarized in Table \ref{tab:sec1_summary}. Photographs of the four samples were taken under different background lighting and their brightness are uncorrelated with sample properties.
	}\label{Fig:Sec1_MonolithAerogels}

\end{figure}

\begin{table}[!htbp]
	\begin{tabular}{||c|c|c|c|c|c|c|c|}
		\hline
		Batch                 & $\rho_{a}$ (mg/cm$^3$)  & Porosity (\%)    & E (kPa)           & S$_{BET}$ (m$^{2}$/g)  & $D_{m}$      & $V_{pore}$ (cm$^3$/g) & $D_{pore} $(nm)   \\ \hline
		P99.0-B30-D3-T90 	  &	 $20.9 \pm 1.1$         & 99.05 $\pm$ 0.05 & 3.51 $\pm$ 0.28   &   $746 \pm 10$         &  1.83        & 47.4                  & 254        \\ \hline
		P99.3-B30-D3-T90      &  $12.2 \pm 0.2$         & 99.45 $\pm$ 0.01 & 1.37 $\pm$ 0.06   &   $625 \pm 23$         &  2.03        & 81.5                  & 521        \\ \hline
		P99.6-B30-D3-T90      &  $8.6\pm 0.6$           & $99.61 \pm 0.03$ & 0.38 $\pm$ 0.05   &   $527 \pm 5$          &  1.97        & 115.8                 & 879        \\ \hline
		P99.8-B30-D3-T90      &  $4.6\pm 0.4$           & $99.79 \pm 0.02$ & 0.16 $\pm$ 0.01   &   $475 \pm 3$          &  2.24        & 216.9                 & 1826       \\ \hline 
		\hline
	\end{tabular}
	\caption{Characterization table for thermally produced silica aerogel , whose porosities are from 99.05\% to 99.79\%. The number of samples used in the measurements can be found in the supplementary materials.}
	\label{tab:sec1_summary}
\end{table}

\begin{figure}[!htbp]
	\includegraphics[width =\columnwidth]{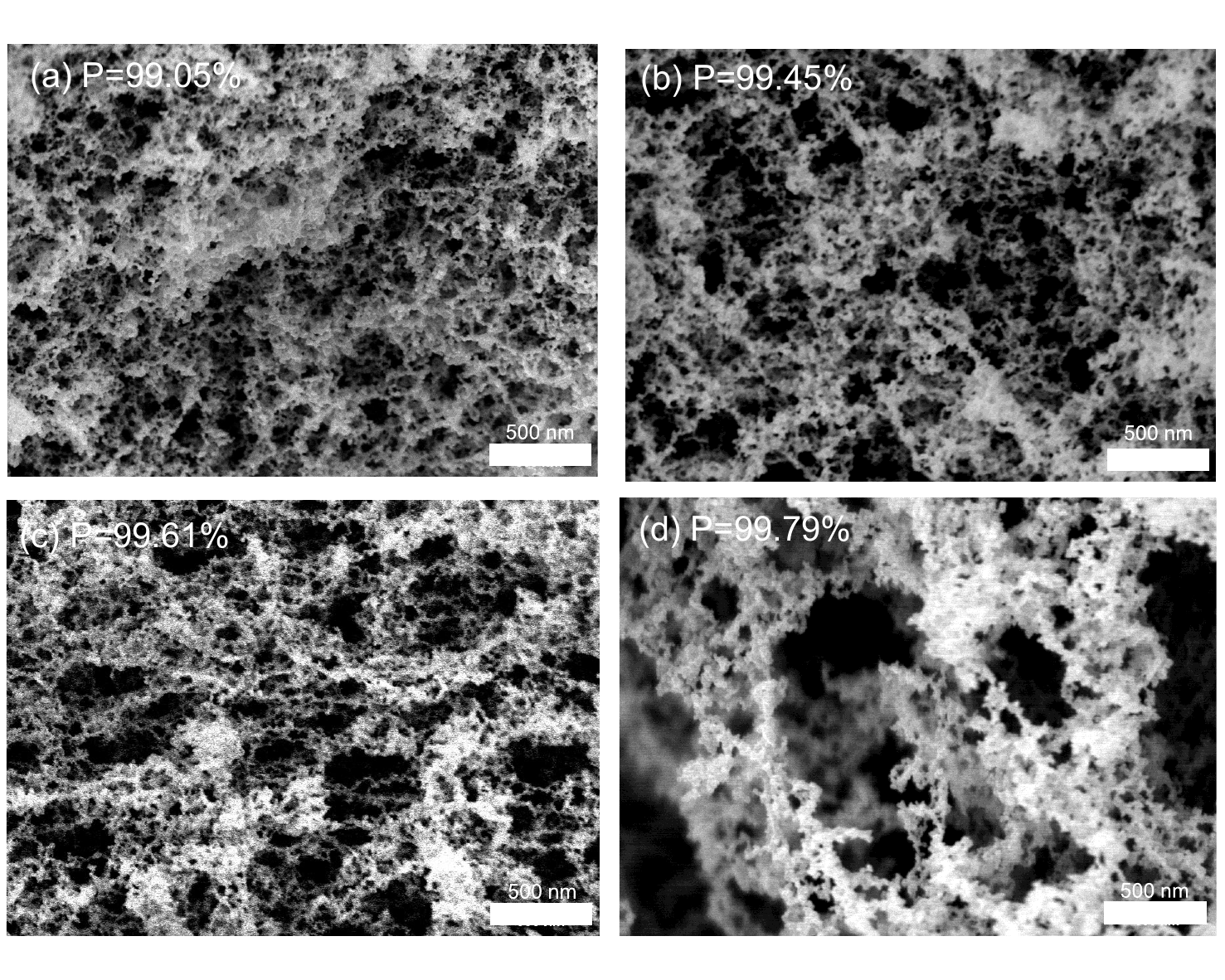}
	\caption{SEM images of low-density silica aerogels with porosities of (a) 99.05\%, (b) 99.45 \%, (c) 99.61\%, and (d) 99.79\%. All samples were coated with an 8 nm osmium layer. Images were acquired at 2 kV with working distances of 3--4 mm. All scale bars represent 500 nm. 
	}\label{Fig:Sec1_SEMImages}
\end{figure}

In this section, silica aerogels with measured porosities of 99.05\%, 99.45\%, 99.61\% and 99.79\% were prepared at fixed base-catalyst loading ($B=30$), the processing temperature ($T=90^\circ$C) and period ($D=3$ days). Figure \ref{Fig:Sec1_MonolithAerogels} shows representative cylindrical specimens used for uniaxial compression measurement. Despite their high porosity, the aerogels retained a cylindrical geometry after supercritical drying without obvious macroscopic cracks or severe deformation upon visual inspection. The measured physical properties are summarized in Table \ref{tab:sec1_summary}. The 99.79\% porosity aerogel sample was obtained from a single successful batch and should therefore be regarded as a proof of feasibility.

Figure \ref{Fig:Sec1_SEMImages} shows SEM images of the silica aerogel samples for qualitative assessment of the aerogel morphology. All samples retain an interconnected silica network. With increasing porosity from 99.05\% to 99.79\%, the network appears increasingly open and tenuous, with larger apparent voids. To show the morphology of the 99.79\% porosity sample over a wider field of view, low-magnification SEM images are provided in Fig. \ref{Fig:SM1_SEM99.79}.

\begin{figure}[!htbp]
	\includegraphics[width =\columnwidth]{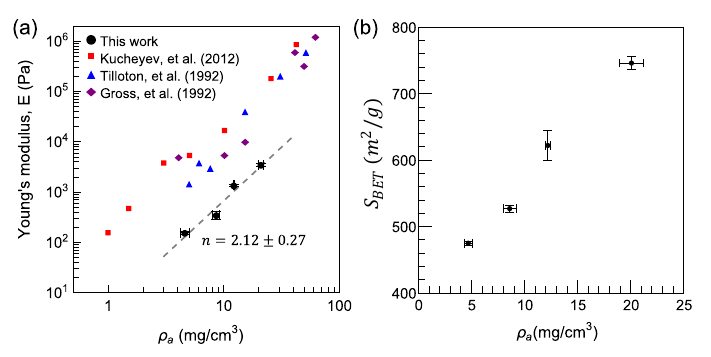}
	\caption{(a) Apparent Young's modulus $E$ of low-density silica aerogels as a function of density. The filled circles denote the  one-step samples whose measured porosities range from 99.05\% to 99.79\%. The dashed line is a power-law fit, $E = A \rho^n$, giving $n = 2.12\pm 0.27$ in our samples. Literature data from Kucheyev et al.\cite{Adv.Mat.24.776.Kucheyev}, Tillotson et al.\cite{J.Non.Crys.Sold.145.44.Tillotson}, and Gross et al.\cite{PhysRevB.45.12774.Gross} are shown for comparison. (b) BET specific surface area, $S_{BET}$, of the present samples as a function of $\rho_a$.
	}\label{Fig:Sec1_Modulus_BET}
\end{figure}

Figure \ref{Fig:Sec1_Modulus_BET} shows the apparent Young's modulus of the prepared silica aerogels as a function of aerogel density $\rho_{a}$ on a log-log scale. As the density increases from 4.6 to 20.9 mg/cm$^3$, the modulus increases from 0.16 to 3.51 kPa. A log-log fit to the data from four batches yields an empirical power-law relation of $E\propto \rho_a^{2.12\pm0.27}$. Within the standard error of the fit, this exponent is consistent with the value of 2.2 previously reported for low-density silica aerogels prepared using a two-step method\cite{Adv.Mat.24.776.Kucheyev}. Previous low-density data obtained from uniaxial compression \cite{J.Non.Crys.Sold.145.44.Tillotson} and acoustic velocity measurements\cite{PhysRevB.45.12774.Gross} also show qualitatively similar density dependence. In contrast, larger exponents in the range of 3--4 have been reported for denser silica aerogels\cite{J.Mat.Research.4.688.Woignier}. These comparisons indicate that the present samples exhibit a relatively weak apparent modulus--density dependence within the investigated ultra-low-density range. However, because the sol composition was adjusted to obtain the different porosities and only one batch was prepared for each composition, the fitted exponent should be regarded as an empirical trend for this formulation-dependent density series, rather than as a density-only scaling law.

Although the present samples exhibit a Young's modulus--density exponent comparable to those previously reported for other low-density silica aerogels, their modulus values generally lie about one order of magnitude below literature values within the overlapping density regime. Apparatus compliance accounts for at most a 2\% correction and thus cannot explain this discrepancy. However, a direct comparison is limited by differences in synthesis routes and measurement methods. Nevertheless, the results demonstrate that monolithic silica aerogels with porosities as high as 99.79\% can be obtained through a thermally assisted one-step route while retaining measurable elastic stiffness. As discussed in the following subsection, the stiffness of the $99.0$\% aerogels can be further enhanced by increasing the total processing period and the base-catalyst loading.


The BET specific surface area $S_{BET}$ shown in Fig. \ref{Fig:Sec1_Modulus_BET}(b) increases monotonically with $\rho_a$, from approximately 480 m$^2$/g at 4.6 mg/cm$^3$ to about 750 m$^2$/g at 20.9 mg/cm$^3$. In general, $S_{BET}$, reflecting the nitrogen-accessible surface area, depends on the nanoscale morphology of the silica aerogel, which is sensitive to synthesis conditions including pH, precursor type, aging, and temperature\cite{Mat.3.704.Sinko}. Therefore, $S_{BET}$ cannot be described as a simple function of aerogel density alone. Nevertheless, several studies on higher-density silica aerogels, typically with $\rho_a > $50 mg/cm$^3$, have reported an increase in S$_{BET}$ with decreasing density\cite{J.Non.Crys.Solids.405.135.Dourbash, J.Non.Crys.Solids.209.40.Pajonk, Appl.Sur.Sci.254.574.Sarawade}.

However, this tendency is not necessarily maintained in the ultra-low-density regime. Relatively low BET surface areas have been reported for ultra-low-density silica aerogels\cite{J.Non.Crys.Sold.145.44.Tillotson, J.Non.Crys.Solids.355.492.Chao, J.Non.Crys.Solids.225.96.Kocon}. Moreover, Chao et al. \cite{J.Non.Crys.Solids.355.492.Chao} and Kocon et al. \cite{J.Non.Crys.Solids.225.96.Kocon} reported that $S_{BET}$ of ultra-low-density silica aerogels decreases with decreasing density. Tillotson and Hrubesh\cite{J.Non.Crys.Sold.145.44.Tillotson} and Chao et al.\cite{J.Non.Crys.Solids.355.492.Chao} suggested that such low values may arise from small pores not fully accessible to nitrogen molecules in the ultra-low-density aerogels. While this possibility cannot be excluded, the SEM images in Fig. \ref{Fig:Sec1_SEMImages} and Fig. \ref{Fig:SM1_SEM99.79} show larger apparent voids as the density decreases, suggesting a more open and coarser aerogel network. Such network coarsening may also contribute to the decrease in $S_{BET}$. The simultaneous increase in V$_{pore}$ and decrease in $S_{BET}$ are reflected in the increase in the effective pore diameter D$_{pore}$ from 254 to 1826 nm shown in Table \ref{tab:sec1_summary}.


\begin{figure}[!htbp]
	\includegraphics[width =\columnwidth]{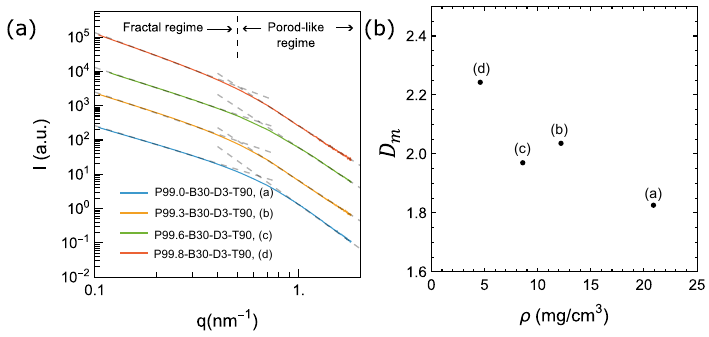}
	\caption{(a) SAXS intensity profiles of silica aerogels with porosities ranging from 99.05\% ($20.9~\mathrm{mg/cm^3}$) to 99.79\% ($4.6~\mathrm{mg/cm^3}$), prepared by a thermally assisted one-step method during gelation. The profiles are vertically shifted for clarity. Dashed lines indicate the power-law fitting regions in the mass-fractal and Porod-like regimes. (b) Mass-fractal dimension $D_m$ as a function of bulk density $\rho$. The $D_m$ values were obtained from the mass-fractal power-law fits using Eq.~(\ref{eq:mass_fractal}). The uncertainty in $D_m$ was less than 0.01 for all samples and is smaller than the symbol size. 
	}
	\label{Fig:Sec1_SAXS}
\end{figure}


Figure \ref{Fig:Sec1_SAXS}(a) shows the SAXS profiles of the low-density silica aerogels over the $q$ range of 0.1 -- 2 nm$^{-1}$. All profiles exhibit power-law behavior in the intermediate $q$ regime, indicating mass-fractal networks. At higher $q$, the scattering curves show a steeper decay, suggesting a crossover toward a Porod-like regime. The fitted mass-fractal dimension $D_m$ and high-$q$ exponent $\alpha$ are summarized in Table \ref{tab:sec1_summary} and Table \ref{tab:SM1}, respectively. Because no clear low $q$ plateau is observed within the measured $q$ range, the correlation length $\xi$ was not extracted. 

The extracted $D_m$ values shown in Fig. \ref{Fig:Sec1_SAXS}(b) range from 1.8 to 2.3. $D_{m}$ is sensitive to synthesis conditions such as pH, temperature, and gel aging duration and is not determined solely by bulk density\cite{Gels.7.1.Woignier, PhysRevB.37.6500.Vacher}. The present $D_m$ values are close to the range of 1.8--2.0 typically reported for base-catalyzed silica aerogels\cite{Gels.7.1.Woignier}, except for the 99.79\% porosity sample. While a larger $D_m$ corresponds to a more compact and space-filling mass distribution within the fractal cluster, it does not necessarily imply a higher bulk density. Although $D_m$ shows an overall increase with decreasing bulk density, the limited number of data points and the non-monotonic variation prevent a quantitative scaling interpretation.

In summary, the reduction in stiffness with decreasing density is accompanied by a more open and coarser silica network. The decrease in $S_{BET}$ and the increase in the effective pore diameter are qualitatively consistent with this structural evolution. However, the extracted mass-fractal dimension alone does not provide a quantitative explanation for the observed modulus--density relation. The following subsection examines how mechanical and structural properties vary with synthesis conditions at nearly fixed density. 

\FloatBarrier

\subsection{Dependence of Low-Density 99.0\% Aerogels on Synthesis Conditions }

\begin{table}[!t]
	\begin{tabular}{|c|c|c|c|c|c|c|c|}
		\hline
		Index &Batch             & $\rho_{a}$ (mg/cm$^3$)   & Porosity (\%)      & E (kPa)           & S$_{BET}$ (m$^{2}$/g) & $D_{m}$   &   $D_{pore}$ (nm)   \\ \hline
		 (1)  &P99.0-B03-D8-T90  &$20.2 \pm 0.3$           & 99.08 $\pm$ 0.02	  & 3.54 $\pm$ 0.14   & 288 $\pm$ 3           &	2.11	  &	681		     	  \\ \hline   
		 (2)  &P99.0-B10-D8-T90  &$20.7 \pm 1.3$           & 99.06 $\pm$ 0.06	  & 6.49 $\pm$ 0.58   & 409 $\pm$ 5           & 1.99	  &	468		     	  \\ \hline   
		 (3)  &P99.0-B15-D8-T90  &$20.6 \pm 0.8$           & 99.06 $\pm$ 0.04	  & 7.6 $\pm$  0.8 	  & 415 $\pm$ 19          &	1.86	  &	463 	     	  \\ \hline   
		 (4)  &P99.0-B30-D8-T90  &$20.4 \pm 0.6$           & 99.07 $\pm$ 0.03	  & 12.1 $\pm$ 1.2	  & 514 $\pm$ 14          & 1.86	  &	377		     	  \\ \hline   
		 (5)  &P99.0-B30-D3-T90  &$20.9 \pm 1.1$           & 99.05 $\pm$ 0.05   & 3.51 $\pm$ 0.28   & 746 $\pm$ 10          & 1.83      &   254               \\ \hline   
		 (6)  &P99.0-B30-D5-T90  &$19.9 \pm 0.4$           & 99.09 $\pm$ 0.02	  & 8.50 $\pm$ 0.70   & 328 $\pm$ 2           & 1.68	  &   607				  \\ \hline   
		 (7)  &P99.0-B30-D8-T22  &$19.9 \pm 0.2$           & 99.09 $\pm$ 0.01	  & 29.5 $\pm$ 3.3 	  & 332 $\pm$ 10		  & 1.63	  &	600			      \\ \hline   
		 (8)  &P99.0-B30-D8-T65  &$20.6 \pm 0.2$           & 99.06 $\pm$ 0.01	  & 21.4 $\pm$ 1.7	  & 349 $\pm$ 5			  & 1.77	  &	551		     	  \\ \hline   
	\end{tabular}
	\caption{Characterization table for silica aerogels thermally assisted with measured porosities ranging from 99.05\% to 99.09\%. }
	\label{tab:11}
\end{table}

In this subsection, we examine the effect of base-catalyst loading $B$, processing temperature $T$, and the processing period $D$ on the mechanical and structural properties of silica aerogels with nearly identical mean porosities of 99.05\% --99.09\%. The properties of each batch are summarized in Table \ref{tab:11}. Because SAXS profiles of the 99.0\% porosity samples prepared under different processing conditions showed broadly similar scattering behavior over the measured $q$-range, the full set of SAXS profiles is provided in Fig. \ref{Fig:SM2_SAXS}, while the main text focuses on the fitted structural parameters.


\subsubsection{The Effect of Base-Catalyst Loading $B$}

To examine the effect of base-catalyst loading $B$, four silica aerogel batches (P99.0-B03-D8-T90, P99.0-B10-D8-T90, P99.0-B15-D8-T90, and P99.0-B30-D8-T90) were prepared at fixed nominal processing conditions ($T=90^\circ$C and $D=8$ days), while $B$ was varied from 3 to 30. The vial measurements suggest that, despite the dependence of gelation time on $B$, gelation occurred early relative to the total processing period under all four conditions. Thus, differences in post-gel aging duration are expected to be small compared with the total processing period, although the exact gel points in the autoclave were not determined.

As shown in Fig. \ref{Fig:SummaryQuantities} (a), the apparent Young's modulus increased monotonically with  $B$, from 3.54 kPa at $B=3$ to 12.1 kPa at $B=30$, despite the nearly constant porosity. Similar catalyst-dependent stiffening at nearly constant density was reported by Zimmerman et al. \cite{JLTP.171.745.Zimmerman} and Babiarczuk et al.\cite{J.Non.Crys.Solids.606.122171.Babiarczuk}. 

Similar to the modulus, the BET specific surface area $S_{BET}$ shown in Fig.\ref{Fig:SummaryQuantities}(b) generally increased with $B$ from 288 m$^2$/g at $B=3$ to 514 m$^2$/g at $B=30$. The values at $B=10$ and $B=15$ were comparable (409 m$^2$/g and 415 m$^2$/g, respectively). Similar increases in $S_{BET}$ with NH$_4$OH concentration were reported for TMOS-based silica aerogels by Babiarczuk et al.\cite{J.Non.Crys.Solids.606.122171.Babiarczuk} and Shi et al.\cite{gels.8.744.Shi}. Also, Tamon et al.\cite{J.Coll.Int.Sci.188.162.Tamon} observed an increase in S$_{BET}$ with increasing NH$_3$/TMOS ratio.

As shown in Fig. \ref{Fig:SummaryQuantities}(c), $D_m$ generally decreased with increasing $B$, from 2.11 to 1.86. The decrease in $D_m$ indicates a less space-filling mass distribution at higher $B$ within the mass-fractal regime probed by SAXS. In qualitative agreement with SAXS results, the representative SEM images for $B=3$ and 30 in Fig. \ref{Fig:Sec2_SEM_images} (b) and (e) show a more open, ramified network with larger apparent void regions at $B=30$ and a compact and space-filling morphology at $B=3$.

These structural changes may reflect the influence of $B$ on sol-gel reaction kinetics. Increasing NH$_4$OH loading can alter the relative rates of TMOS hydrolysis and silanol condensation, thereby modifying the formation, growth, and aggregation of silica species before gelation. Babiarczuk et al.\cite{J.Non.Crys.Solids.606.122171.Babiarczuk} proposed that increasing the NH$_4$OH concentration shortens the gelation time and limits particle growth before gelation, thereby producing smaller silica particles with a larger specific surface area. Accordingly, the increase in $S_{BET}$ and the decrease in $D_m$ with increasing $B$ suggest that smaller or more nitrogen-accessible silica building units may form a more open network. Furthermore, the increase in $E$ accompanied by changes in $S_{BET}$ and $D_{m}$ at nearly constant bulk density suggests that the spatial arrangement of silica may influence the elastic response\cite{J.Non.Crys.Solids.606.122171.Babiarczuk, J.Mat.Research.4.688.Woignier}. However, other structural factors such as interparticle connectivity, particle size, and neck geometry, may also play an important role. These structure-property relationships are discussed further in Sec.\ref{subsubsec:Relation}.


\subsubsection{The effect of the processing period}\label{subsubsec:period}

\begin{figure}[!t]
	\includegraphics[width =\columnwidth]{"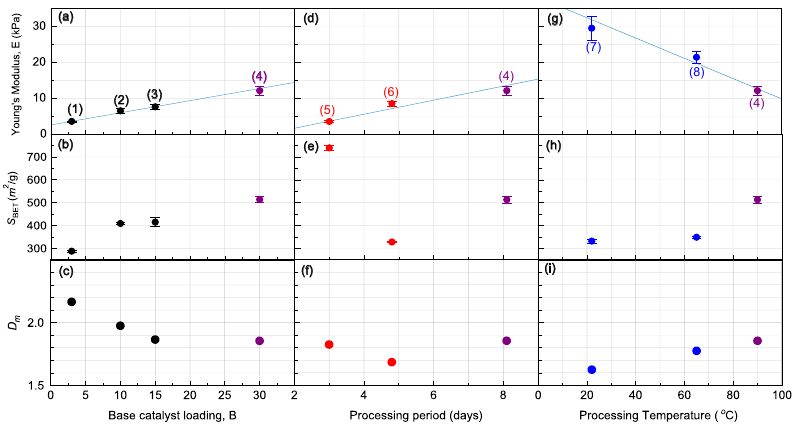"}
	\caption{Effects of base-catalyst loading $B$, processing period $D$, and processing temperature $T$ on the mechanical and structural properties of silica aerogels with nearly identical porosities. Panels (a)--(c), (d)--(f), and (g)--(i) show the results for varying $B$, $D$, and $T$, respectively. Within each set, the panels show the apparent Young's modulus $E$, BET specific surface area $S_{BET}$, and mass-fractal dimension $D_m$, respectively. The lines in panels (a), (d), and (g) are guides to the eye and do not represent fits. The numbers identify individual batches listed in Table \ref{tab:11}.
	}\label{Fig:SummaryQuantities}
\end{figure}

\begin{figure}[!t]
	\includegraphics[width =\columnwidth]{"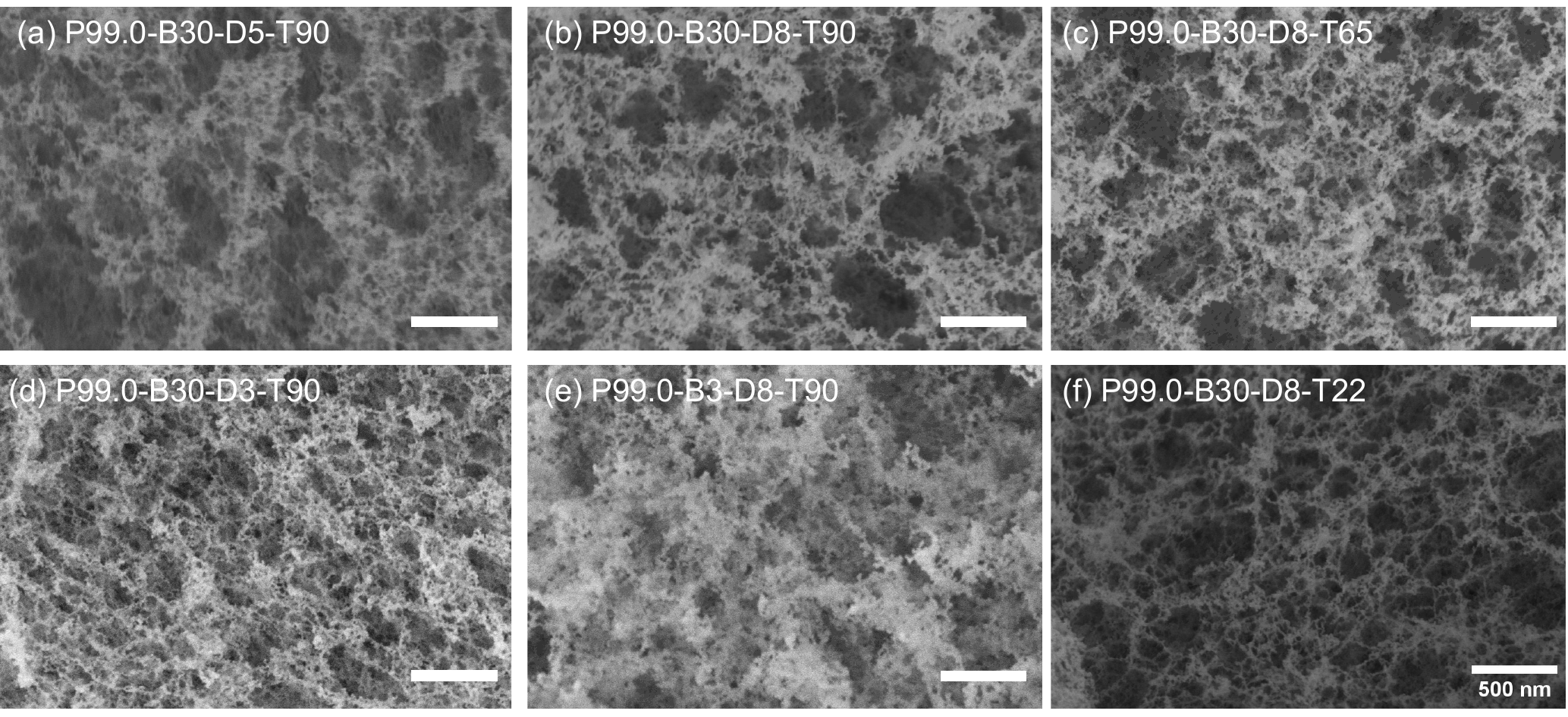"}
	\caption{SEM images of six silica aerogels with nearly fixed porosities in the narrow range from 99.05\% to 99.09\%. All samples were coated with an 8-nm-thick Os layer and imaged at an accelerating voltage of 2 kV. All scale bars represent 500 nm.  
	}\label{Fig:Sec2_SEM_images}
\end{figure}

To examine the effect of the processing period, three batches (P99.0-B30-D3-T90, P99.0-B30-D5-T90, and P99.0-B30-D8-T90) were prepared at fixed $B=30$ and $T=90^\circ$C while $D$ was varied from 3 to 8 days. The vial measurements suggest that gelation occurred early in the processing period. Therefore, differences in $D$ are interpreted primarily as differences in post-gel aging duration, although the exact aging duration is unknown.

As shown in Fig. \ref{Fig:SummaryQuantities}(d), the apparent Young's modulus $E$ increased monotonically with $D$, from 3.51 kPa at $D=3$ to 12.1 kPa at $D=8$. This trend is qualitatively consistent with aging-induced stiffening of silica gels in previous studies\cite{J.Non.Crys.Soilds.121.202.Hdach, Micriporous.Mesoporous.Mater.241.293.iswar}. In contrast, the BET specific surface area $S_{BET}$ did not vary monotonically with $D$, decreasing from 746 m$^2$/g at $D=3$ to 328 m$^2$/g at $D=5$ and then increasing to 514 m$^2$/g at $D=8$ in Fig. \ref{Fig:SummaryQuantities}(e).

Similarly, in Fig. \ref{Fig:SummaryQuantities}(f), $D_m$ decreased from 1.83 at $D=3$ to 1.68 at $D=5$ and subsequently increased to 1.86 at $D=8$. The representative SEM images shown in Fig.\ref{Fig:Sec2_SEM_images} also reveal variations in the silica network morphology. Compared with the relatively fine and uniform structure observed at $D=3$ (Fig.\ref{Fig:Sec2_SEM_images} (d)), the representative SEM images show a more heterogeneous network with large apparent voids at $D=5$ (Fig.\ref{Fig:Sec2_SEM_images} (a)). Large voids and locally coarser network regions are also visible at $D=8$ in Fig.\ref{Fig:Sec2_SEM_images} (b).

While Iswar et al.\cite{Micriporous.Mesoporous.Mater.241.293.iswar} and H{\ae}reid et al. \cite{J.Non.Crys.Solids.185.221.Hareid} reported an overall decrease in surface area with prolonged aging, Pajonk et al.\cite{J.Non.Crys.Solids.209.40.Pajonk}, Omranpour and Motahari\cite{J.Non.Crys.Solids.379.7.Omranpour} and Smitha et al.\cite{Micriporous.Mesoporous.Mater.91.286.Smitha} reported an intermediate maximum in $S_{BET}$. An intermediate minimum in $S_{BET}$, similar to that observed here, was reported by Suh et al. \cite{KJCE.17.101.Suh}, although their precursor chemistry and processing conditions differed from those used in the present study. In contrast to the non-monotonic variation observed here, Iswar et al.\cite{Micriporous.Mesoporous.Mater.241.293.iswar} also found $D_m$ nearly constant during aging. These contrasting observations indicate that the evolution of $S_{BET}$ and $D_m$ depends on the specific synthesis and aging conditions.


\subsubsection{The effect of processing temperature}

To examine the effect of processing temperature $T$, three batches (P99.0-B30-D8-T22, P99.0-B30-D8-T65, and P99.0-B30-D8-T90) were prepared at fixed $B=30$ and $D=8$ days, with $T=22$, 65, and 90 $^\circ$C. Unlike the processing period series, varying $T$ affects the kinetics of both gelation and aging, as well as the post-gel aging duration. Since the batches processed at 65 and 90 $^\circ$C were heated to the target temperature over approximately 10 h and their gel points were not directly observed, aging duration cannot be determined. Therefore, the results reflect the overall effects of target processing temperature under a fixed $D$, rather than isolated effects of temperature at a common aging time.

As shown in Fig. \ref{Fig:SummaryQuantities} (g), the apparent Young's modulus $E$ decreased monotonically with increasing $T$, from 29.5 kPa at $T=22^\circ$C to 12.1 kPa at $T=90^\circ$C, despite the nearly constant porosity. In contrast, BET specific surface area $S_{BET}$ shown in Fig.\ref{Fig:SummaryQuantities} (h) increased from 332 to 349 to 514 m$^2$/g with $T$. Similar trends can be found in the data reported by Omranpour and Motahari\cite{J.Non.Crys.Solids.379.7.Omranpour} for silica aerogels aged in methanol, although the bulk density also slightly decreased. In the study by H{\ae}reid et al. \cite{J.Non.Crys.Solids.185.221.Hareid}, wet-gel stiffness peaked earlier at higher aging temperatures and then decreased, so that at sufficiently long aging times the gels aged at higher temperature were softer. They attributed the loss of stiffness during prolonged aging to continued coarsening. However, the specific surface area of their aerogels decreased more rapidly at higher aging temperatures.

Figure \ref{Fig:SummaryQuantities} (i) shows that  $D_m$ increases monotonically with $T$, from 1.63 at 22$^\circ$C to 1.77 at 65$^\circ$C and 1.86 at 90$^\circ$C.  The representative SEM images in Fig. \ref{Fig:Sec2_SEM_images} show finer silica strands with numerous small apparent voids at T=22$^\circ$C (Fig. \ref{Fig:Sec2_SEM_images} (f)) and a locally denser, coarser network separated by larger apparent voids at T=90$^\circ$C (Fig. \ref{Fig:Sec2_SEM_images} (b)).

Although increasing $B$ and $T$ both accelerated gelation in the vial measurements, their effects on $D_m$ and $E$ were opposite at fixed $D$. Furthermore, despite the expected longer aging period at higher $T$, the decrease in $E$ with increasing $T$ contrasts with the stiffening observed with increasing $D$ at $T=90^\circ$C in Sec. \ref{subsubsec:period}. These observations suggest that  structural evolution depends on  the relative kinetics of particle growth, aggregation, and subsequent aging rather than simply on shorter gelation or longer aging times. Other structural features, such as interparticle bonding and network connectivity, may also contribute to the observed stiffness variations.

\subsubsection{Relationship between Mechanical and Structural Properties}\label{subsubsec:Relation}

\begin{figure}[!t]
	\includegraphics[width =\columnwidth]{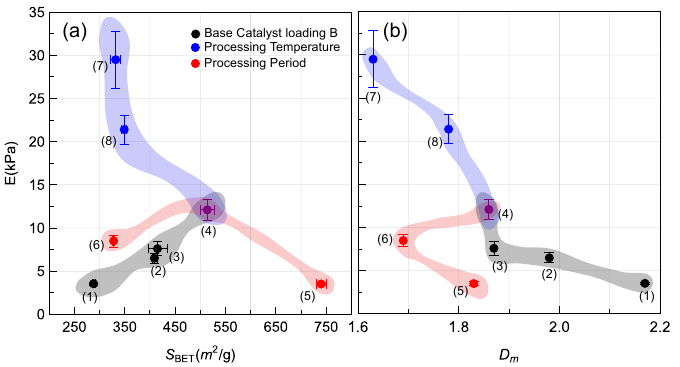}
	\caption{
		Apparent Young's modulus $E$ as a function of (a) BET specific surface area $S_{BET}$ and (b) mass-fractal dimension $D_m$ for silica aerogels with nearly identical porosities.  Black, blue, and red represent the base-catalyst loading $B$, processing temperature $T$, and processing period $D$ series, respectively. The numbers identify individual batches listed in Table \ref{tab:11}. Batch (4) is common to all three series. The shaded areas are guides to the eye and do not represent statistical confidence intervals.
	}\label{Fig:RelationMecGeo}
\end{figure}

Although the aerogel batches prepared under different synthesis conditions exhibited similar porosities of 99.05\%--99.09\%, the corresponding apparent Young's modulus varied from 3.51 to 29.5 kPa. Considering the corresponding bulk density range of 19.9--20.9 mg/cm$^3$, a power-law scaling, $E\propto \rho^{n}$ with $n\approx $2.2-3.7\cite{Adv.Mat.24.776.Kucheyev, J.Mat.Research.4.688.Woignier}, would predict a maximum modulus ratio of approximately 1.2. Therefore, the observed approximately eightfold variation in $E$ cannot be readily explained by differences in bulk density alone.

To examine the structural dependence of stiffness, Fig. \ref{Fig:RelationMecGeo} shows $E$ as a function of $S_{BET}$ and $D_m$ for different synthesis conditions. As shown in Fig. \ref{Fig:RelationMecGeo}(a), $E$ increases with $S_{BET}$ in the base-catalyst loading series but decreases in the processing temperature series, while the processing period series shows a non-monotonic relationship. Moreover, two branches with similar $S_{BET}$ values of 328--332 m$^2$/g exhibit a substantial difference from 8.5 to 29.5 kPa, respectively.  These observations suggest that the relation between $E$ and $S_{BET}$ depends on the synthesis conditions and $S_{BET}$ is insufficient to describe the observed variations in $E$.  Figure \ref{Fig:RelationMecGeo}(b) shows the relation between $E$ and $D_m$. In both the base-catalyst loading and processing temperature series, $E$ generally decreases with increasing $D_m$. However, the processing period series does not follow this trend, exhibiting non-monotonic behavior. Therefore, as with $S_{BET}$, $D_m$ alone does not account for the observed modulus variations.

In theory, the Young's modulus of silica aerogels depends not only on their bulk density, but also on the connectivity and geometry of the load-bearing network. Unlike the idealized open-cell foam model by Gibson and Ashby\cite{ProcRSocA.382.1782.Gibson}, in which $E\propto \rho^2$, the disordered and tenuous structure of aerogels leads to localized load transfer through a limited number of interparticle connections, resulting in a higher exponent of approximately 3.1--3.6\cite{J.Non.Crys.Solids.285.216.Ma, IntJSolidsStruct.39.4605.Ma, JNonCrysSolids277.127.Ma, J.Phys.Chem.B.125.1944.Abdusalamov, J.SolGel.Sci.Tech.114.98.Aney} in denser aerogels. In addition, pore-size distribution\cite{Mat.11.214.Ma, PhysRevE.103.043001.Rege}, primary particle size\cite{Soft.Mat.10.6266.Liu} and distribution\cite{JPhysChemB.117.7095.Carlos}, and interparticle neck geometry\cite{J.Phys.Chem.B.125.1944.Abdusalamov, Mat.16.230.Ratke} can influence the mechanical response. Importantly, the mass-fractal dimension does not uniquely determine the mechanical connectivity of the aerogel network. Campo and Barbero\cite{JNonCrysSolids.358.728.Barbero, JNonCrysSolids.358.721.Campo} distinguished the overall mass distribution from the mechanically active structure while Abdusalamov et al.\cite{Soft.Matt.17.7350.Abdusalamov} demonstrated that networks with the same fractal dimension can exhibit different pore distributions and particle interconnectivities. These considerations suggest that aerogels with similar densities can exhibit different values of Young's modulus due to differences in their load-bearing connectivity and local network geometry.

From a synthesis perspective, the initial silica network is established during gelation and can be further modified during aging. The catalyst concentration and the temperature can alter the relative kinetics of TMOS hydrolysis and silanol condensation, thereby affecting the formation, growth and aggregation of silica particles. Consequently, samples with similar density may develop different silica networks. Furthermore, during aging, continued condensation and coarsening, including Ostwald ripening, may further modify particle contacts and interparticle necks. Such structural evolution does not necessarily involve monotonic changes in $S_{BET}$ and $D_m$.

Overall, the variations in the apparent Young's modulus among samples with nearly identical porosities (99.05\%--99.09\%) were not consistently correlated with $S_{BET}$ or $D_m$ across the different synthesis series. This suggests that the elastic response may also depend on other microscopic features of the silica network such as interparticle bonding and load-bearing connectivity, which can vary with synthesis conditions. However, $D_{m}$ and $S_{BET}$ capture only limited aspects of the network structure and do not directly quantify the connectivity of the load-bearing backbone. A similar lack of correlations between Young's modulus and $S_{BET}$, $D_m$ and pore width was reported for higher-density nanoparticle-based silica aerogels and xerogels by Marszewski et al. \cite{Micriporous.Mesoporous.Mater.330.111569.Marszewski}. Further studies using TEM for particle-level characterization and electron tomography for 3D structural analysis may be needed to quantify these microscopic features.


\section{CONCLUSION} \label{sec:conclusion}
In this work, we demonstrated a thermally assisted one-step TMOS route for monolithic silica aerogels with porosities of 99.05--99.79\%. Separate small-volume vial tests showed that heating reduced the approximate wet-gel formation time from several days to the hour scale. Across this density range, the apparent Young's modulus decreased from 3.51 to 0.16 kPa with density decreasing from 20.9 to 4.6 mg/cm$^3$, following $E\propto \rho_a^{2.12\pm0.27}$. SEM images exhibited a more open and coarser morphology at lower densities, while SAXS revealed mass-fractal scaling; the BET specific surface area also decreased with decreasing density.

At a nearly fixed porosity of approximately 99.07\%, variations in the processing period, base-catalyst loading, and processing temperature produced apparent Young's modulus values ranging from 3.51 to 29.5 kPa. Increasing the base-catalyst loading increased $E$ and $S_{BET}$ while decreasing $D_m$. Increasing the processing period also increased $E$, although $S_{BET}$ and $D_m$ changed non-monotonically. In contrast, increasing the processing temperature decreased $E$ despite increases in $S_{BET}$ and $D_m$. These trends indicate that neither $D_{m}$ nor $S_{BET}$ alone consistently accounts for these variations, suggesting that synthesis-dependent changes in microscopic networks, potentially involving interparticle bonding and load-bearing connectivity, contribute to the elastic response. These microscopic features were not directly resolved in this study and remain to be investigated.


\section*{acknowledgments}
This research was supported by NSF Division of Materials Research Grants No. DMR-2210112 and No. DMR-2614693. The work made use of the Northwestern University Jerome B. Cohen X-ray Diffraction Core Facility (RRID:SCR017866) supported by the MRSEC program of the National Science Foundation (DMR-2308691) at the Materials Research Center of Northwestern University. This work also made use of the EPIC facility (RRID: SCR026361) of Northwestern University’s NUANCE Center, which has received support from the IIN and Northwestern's MRSEC program (NSF DMR-2308691). The work performed at the Reactor Engineering and Catalyst Testing (REACT) Core Facility of the Northwestern University Center for Catalysis and Surface Science (CCSS) was supported by a grant from the DOE (DE-SC0001329).  Partial support for instrumentation in REACT is also provided by the National Science Foundation Materials Research Center at Northwestern University under award number NSF DMR-2308691.

\section*{Declaration of competing interests}
The authors declare that they have no known competing financial interests or personal relationships that could have appeared to influence the work reported in this paper.

\clearpage
\newpage
\section*{Supplementary Material}

\setcounter{figure}{0}
\setcounter{table}{0}

\renewcommand{\thefigure}{S\arabic{figure}}
\renewcommand{\thetable}{S\arabic{table}}

\begin{table}[!h]
	\begin{ruledtabular}
		\begin{tabular}{cccccc}
			Batch             & n$_{\text{specimens}}$ & density (mg/cm$^3$)       & Porosity (\%)    & $n_{\text{mod}}$ & $\alpha$  \\ \hline
			P99.0-B30-D3-T90  &	16                     & $20.9 \pm 1.1$            & 99.05 $\pm$ 0.05 &	4				 &	4.26	\\ \hline  
			P99.3-B30-D3-T90  & 3                      & $12.2 \pm 0.2$            & 99.45 $\pm$ 0.01 &	3				 &	3.89	\\ \hline
			P99.6-B30-D3-T90  & 10                     & $8.6  \pm 0.6$            & 99.61 $\pm$ 0.03 &	5				 &	3.87	\\ \hline
			P99.8-B30-D3-T90  & 7                      & $4.6  \pm 0.4$            & 99.79 $\pm$ 0.02 &	2				 &	3.84	\\ \hline
			P99.0-B30-D5-T90  & 18                     & $19.9 \pm 0.4$            & 99.09 $\pm$ 0.02 &	5				 &	3.55\\ \hline   
			P99.0-B03-D8-T90  & 7                      & $20.2 \pm 0.3$            & 99.08 $\pm$ 0.02 &	4				 &	3.52\\ \hline   
			P99.0-B10-D8-T90  & 7                      & $20.7 \pm 1.3$            & 99.06 $\pm$ 0.06 &	6				 &	3.72\\ \hline   
			P99.0-B15-D8-T90  & 15                     & $20.6 \pm 0.8$            & 99.06 $\pm$ 0.04 &	10				 &	3.72\\ \hline   
			P99.0-B30-D8-T90  & 10                     & $20.4 \pm 0.6$            & 99.07 $\pm$ 0.03 &	6				 &	3.97\\ \hline   
			P99.0-B30-D8-T65  & 13                     & $20.6 \pm 0.2$            & 99.06 $\pm$ 0.01 &	6				 &	4.05\\ \hline   
			P99.0-B30-D8-T22  & 13                     & $19.9 \pm 0.2$            & 99.09 $\pm$ 0.01 &	6				 &	3.91\\          
		\end{tabular}
	\end{ruledtabular}
	\caption{Summary for density and porosity measurements of prepared silica aerogel specimens. Batch labels follow the format P(x)-B(y)-D(z)-T(t), where P indicates the nominal porosity target, B denotes base-catalyst loading, i.e., the amount of aqueous NH$_4$OH solution used as a base-catalyst per mL of H$_2$O, D is the total processing period in days, and T is the target processing temperature in $^\circ$C. n$_{\text{specimens}}$ is the number of monolithic specimens used for density and porosity measurements. Density and porosity are reported as (mean) $\pm$ (standard deviation). n$_\text{mod}$ is the number of specimens used to determine the apparent compressive modulus. For P99.8-B30-D3-T90, only two intact specimens were available for compression testing because of the extreme fragility of the aerogel during specimen preparation and handling. $\alpha$ is a fitted value from SAXS measurement at high $q$-regime.}
	\label{tab:SM1}
\end{table}

\begin{figure}[!h]
	\includegraphics[width =\columnwidth]{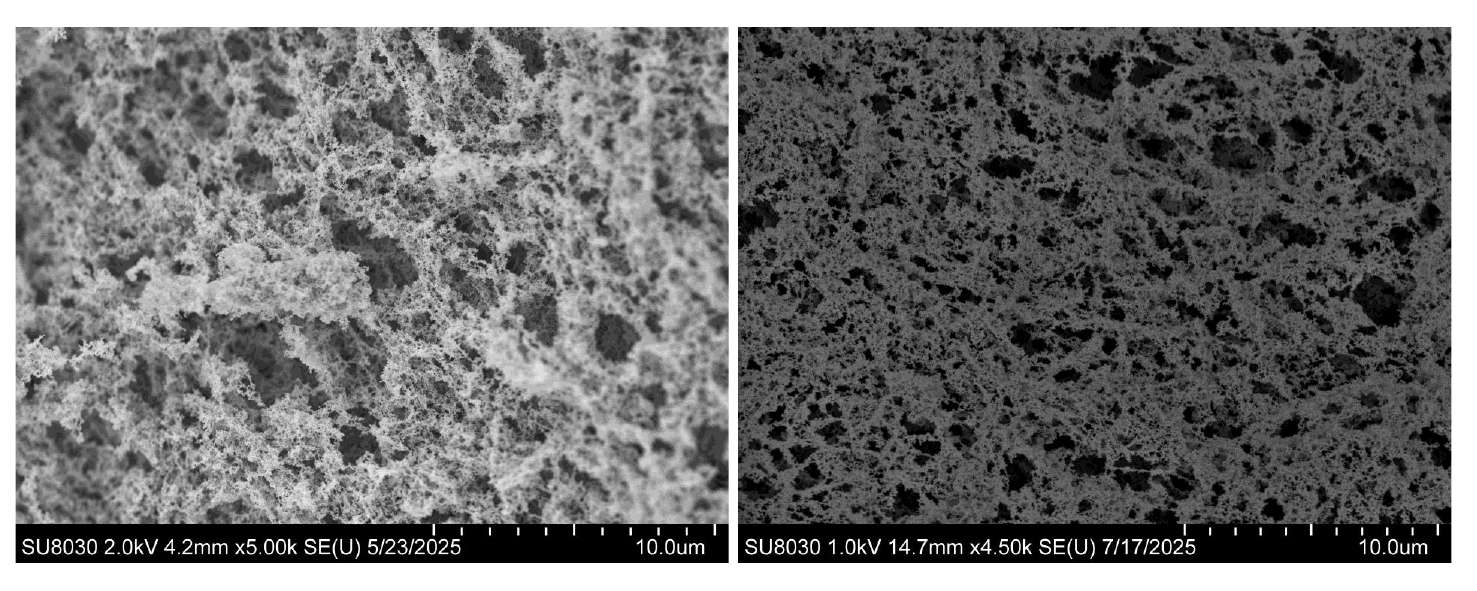}
	\caption{Low-magnification SEM images of the 99.79\% porosity aerogel. The left image shows the low depth of field at 2 kV and the right image shows the large depth of field at 1 kV, respectively.  
	}\label{Fig:SM1_SEM99.79}
\end{figure}

\begin{figure}[!h]
	\includegraphics[width =\columnwidth]{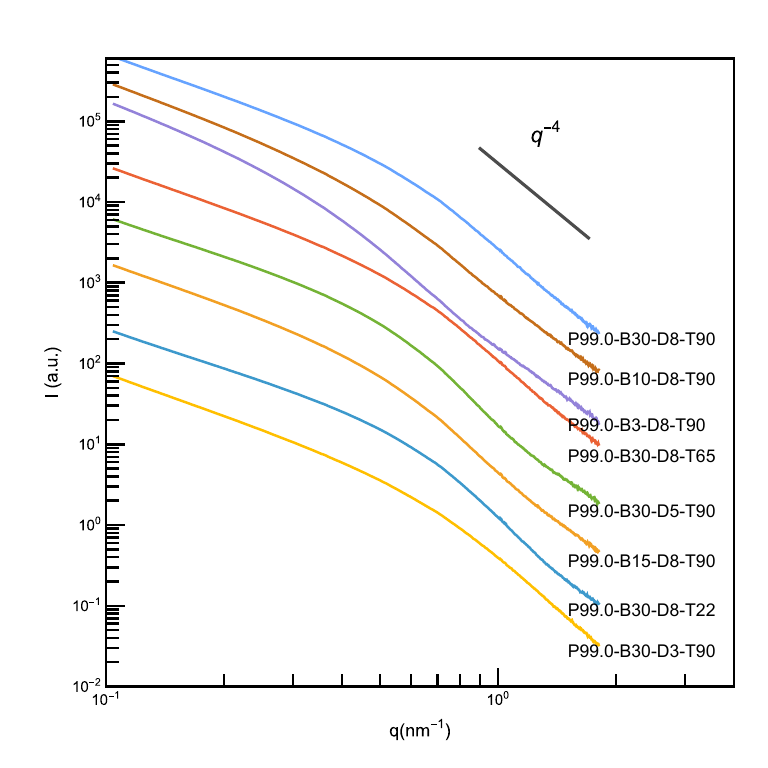}
	\caption{Small-angle X-ray scattering data of 99.05\%--99.09\% aerogels with different synthesis conditions
	}\label{Fig:SM2_SAXS}
\end{figure}

\FloatBarrier
\newpage
\bibliographystyle{apsrev4-2}
\bibliography{reference}

\end{document}